\documentclass[sigplan,10pt]{acmart}

\copyrightyear{2026}
\acmYear{2026}
\setcopyright{cc}
\setcctype{by}
\acmConference[WoAIS '26]{Workshop on AI and Serverless }{December 14--18, 2026}{Tarragona, Spain}
\acmBooktitle{Workshop on AI and Serverless (WoAIS '26), December 14--18, 2026, Tarragona, Spain}
\acmDOI{10.1145/3861043.3861052}
\acmISBN{979-8-4007-3108-2/2026/12}

\usepackage{booktabs}
\usepackage{multirow}
\usepackage{xspace}
\usepackage{algorithm}
\usepackage{algpseudocode}
\usepackage[capitalize,noabbrev]{cleveref}

\newcommand{\sys}{\textsc{BlockGuard}\xspace}   
\usepackage{xcolor}

\newcommand{\Mask}{\mathcal{M}}
\newcommand{\Blocks}{\mathcal{B}}
\newcommand{\Enc}[1]{[\![#1]\!]}

\begin{document}

\title{BlockGuard: Serverless Selective Homomorphic Encryption for Federated Learning}

\author{Amine Barrak}
\affiliation{%
  \institution{Oakland University}
  \city{Rochester}
  \state{MI}
  \country{USA}}
\email{aminebarrak@oakland.edu}

\begin{abstract}
Federated learning (FL) clients share model updates that can leak their
training data. Homomorphic encryption (HE) lets the server sum
the updates while they stay encrypted. Serverless functions can run this aggregation
in parallel and avoid paying for a server that idles most of each round. HE ciphertexts, however, are many times larger
than the weights, so a fully encrypted model exceeds a function's memory. Selective HE, such as MaskCrypt, encrypts only the most
sensitive weights, but these are scattered across the model, which
MaskCrypt aggregates on one server. We present \sys. It
divides the model into blocks (groups of layers): blocks with many sensitive
weights are encrypted whole, the other blocks encrypt only their sensitive
weights, and every block is cut into shards small enough for one function. Functions then aggregate all shards in parallel. On AWS Lambda with 3\,GB functions,
encrypted ResNet-18 and ResNet-34 updates do not fit one function, while
\sys's shards stay below 1.4\,GB. \sys aggregates $1.9$--$2.1\times$ faster
than MaskCrypt in one function, costs $7\times$ less than full HE, and
matches plaintext accuracy. Although encrypting about 10\% of the weights
stops an attacker that guesses the encrypted weights, an attacker that uses
only the unencrypted weights still reconstructs training images, a limit of
partial encryption in general.
\end{abstract}



\maketitle

\section{Introduction}
\label{sec:intro}

In federated learning (FL), clients train locally and a server aggregates
their updates, e.g., with FedAvg~\cite{mcmahan2017fedavg}. The updates leak
training data through gradient inversion~\cite{geiping2020inverting}. Homomorphic encryption (HE) with
CKKS~\cite{cheon2017ckks} lets the server sum ciphertexts without seeing
the values.

Aggregation runs only briefly each round, and a parameter server sits idle
for 80--99.6\% of a round~\cite{barrak2026gradssharding}. Serverless
functions avoid this idle cost and aggregate in parallel, as in $\lambda$-FL~\cite{jayaram2022lambdafl},
LIFL~\cite{qi2024lifl} and GradsSharding~\cite{barrak2026gradssharding}.
HE, however, collides with function limits: CKKS ciphertexts are many
times larger than the weights they encrypt, while a Lambda function has at
most 10,240\,MB of memory and 900\,s~\cite{awslambdaquotas}.

Selective HE lowers this cost by encrypting only the sensitive weights, chosen by a sensitivity map in FedML-HE~\cite{jin2023fedmlhe} or a per-weight score in MaskCrypt~\cite{hu2024maskcrypt}, which reports a complete defense against reconstruction with 1\% of the weights encrypted. Both aggregate on one server, and the selected weights are spread unevenly across layers: they cover most of the first and last layers but little of the large middle layers.

\begin{figure*}[t]
  \centering
  \includegraphics[width=0.95\textwidth]{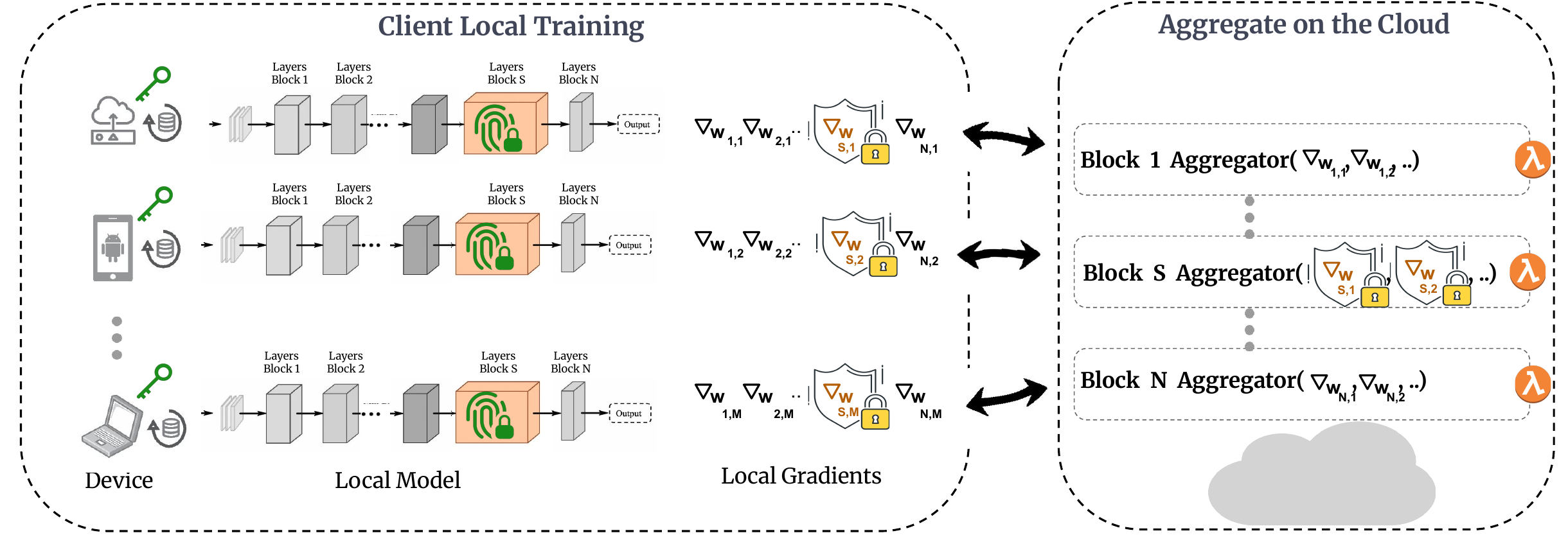}
  \caption{\sys overview. Clients encrypt the sensitive block $S$ under a
  shared key and send the other blocks in plaintext. Per-block serverless
  aggregators ($\lambda$) run in parallel; block $S$'s aggregator sums
  its ciphertexts homomorphically.}
  \label{fig:framework}
  \vspace{-0.3cm}
\end{figure*}

We present \sys (\cref{fig:framework}), which maps the mask of an existing
selector (MaskCrypt here) onto functions. It divides the model into \emph{blocks}, its top-level
modules such as a residual stage. Blocks where the mask is dense are
encrypted whole; sparse blocks encrypt only the masked weights and send the
rest in plaintext. Every block is cut into \emph{shards}, each small
enough for one function's memory, and functions aggregate all shards in
parallel: HE functions add the encrypted shards, plain functions average
the others. Our contributions are:
(i)~a measurement of how CKKS expansion and a selective-HE mask interact with
function limits (\cref{sec:motivation});
(ii)~the design of \sys (\cref{sec:method});
(iii)~an open-source deployment on AWS Lambda, Step Functions and S3
(\cref{sec:impl}); and
(iv)~an end-to-end evaluation of the deployed system on Lambda with
ResNet-18 and ResNet-34, showing that \sys aggregates where one function
runs out of memory, $1.9$--$2.1\times$ faster than a single-function
MaskCrypt deployment and with about $7\times$ lower Lambda aggregation cost
than full HE, and that an attacker who uses only the unencrypted weights
still reconstructs images under selective HE
(\cref{sec:eval,sec:results}). Code, deployment, raw results and scripts
that regenerate every table and figure are publicly
available.\footnote{\url{https://zenodo.org/records/23101156}}

\section{Background and Related Work}
\label{sec:background}

\textbf{Leakage and secure aggregation.} Client updates leak training data:
gradient inversion~\cite{geiping2020inverting} recovers training images by
optimizing dummy inputs whose gradients match the shared ones.
Secure aggregation with pairwise masking~\cite{bonawitz2017secagg} hides
individual updates (masks cancel), but needs a per-round key
agreement among clients and reveals the aggregate.

\textbf{HE for FL.} CKKS~\cite{cheon2017ckks} encrypts vectors of reals and
supports addition and multiplication by plaintext scalars, which is all
weighted FedAvg needs; TenSEAL~\cite{benaissa2021tenseal} packs $N/2$ values
per ciphertext. Selective HE encrypts only part of each update:
FedML-HE~\cite{jin2023fedmlhe} uses a sensitivity map, and
MaskCrypt~\cite{hu2024maskcrypt} lets clients score their weights by how much
exposing them would reveal about local training. Both aggregate on a single
server with one shared key.

\textbf{Serverless FL.} $\lambda$-FL~\cite{jayaram2022lambdafl} and LIFL~\cite{qi2024lifl}
partition \emph{clients} across aggregation functions, so every aggregator
still holds the full model. GradsSharding~\cite{barrak2026gradssharding}
partitions the \emph{model} into $M$ shards averaged independently, bounding
per-function memory by $O(|\theta|/M)$. None of these encrypts updates.
FLFaaSPHE~\cite{liu2026flfaasphe} aggregates Paillier-encrypted whole updates
in functions, for small models whose ciphertexts fit one function. \sys
builds on model partitioning and adds what selective HE needs: shards
differ in whether they are encrypted, how large they may be, and which
function aggregates them, and the partition follows the selector's mask.

\begin{table}[h]
  \centering
  \small
  \caption{Projected memory (MB) of one aggregation function. Bold: above
  Lambda's 10,240\,MB maximum; underlined: above our 3,008\,MB limit.}
  \label{tab:single}
  \begin{tabular}{@{}lrrrr@{}}
    \toprule
    & \multicolumn{2}{c}{Plaintext} & \multicolumn{2}{c}{Full HE} \\
    \cmidrule(lr){2-3}\cmidrule(l){4-5}
    Model, clients & naive & stream & naive & stream \\
    \midrule
    ResNet-18, 10   & 525     & 184     & \underline{9{,}624} & 2{,}710 \\
    ResNet-18, 50   & 2{,}235 & 184     & \textbf{44{,}191}   & 2{,}710 \\
    ResNet-34, 10   & 949     & 299     & \textbf{18{,}196}   & \underline{5{,}048} \\
    ResNet-34, 50   & 4{,}200 & 299     & \textbf{83{,}935}   & \underline{5{,}048} \\
    \bottomrule
  \end{tabular}
  \vspace{-0.4cm}
\end{table}

\vspace{-0.5cm}
\section{Motivation}
\label{sec:motivation}

With TenSEAL~\cite{benaissa2021tenseal} CKKS ($N{=}8192$, moduli
$\{60,40,40,60\}$), one ciphertext stores 4096 values in 331\,KB:
80.9\,B per value versus 4\,B for float32, a $20.2\times$ expansion that
turns a 43\,MB ResNet-18 update into about 864\,MB. Full-HE aggregation in
one function therefore approaches or exceeds Lambda's memory limits
(\cref{tab:single}):
buffered, it passes 10,240\,MB as clients grow; even streamed, ResNet-18
needs about 2.7\,GB and ResNet-34 about 5\,GB, against our 3,008\,MB limit.
Memory is not the only cost: even when full HE is split into shards that
fit, it uploads $6.5\times$ more per client, encrypts $8.5\times$ longer on
the client, and aggregates $6.6$--$12.8\times$ slower than \sys
(\cref{sec:results}), as its functions read $20\times$ more bytes.

\begin{figure}[h]
  \centering
  \includegraphics[width=0.85\columnwidth]{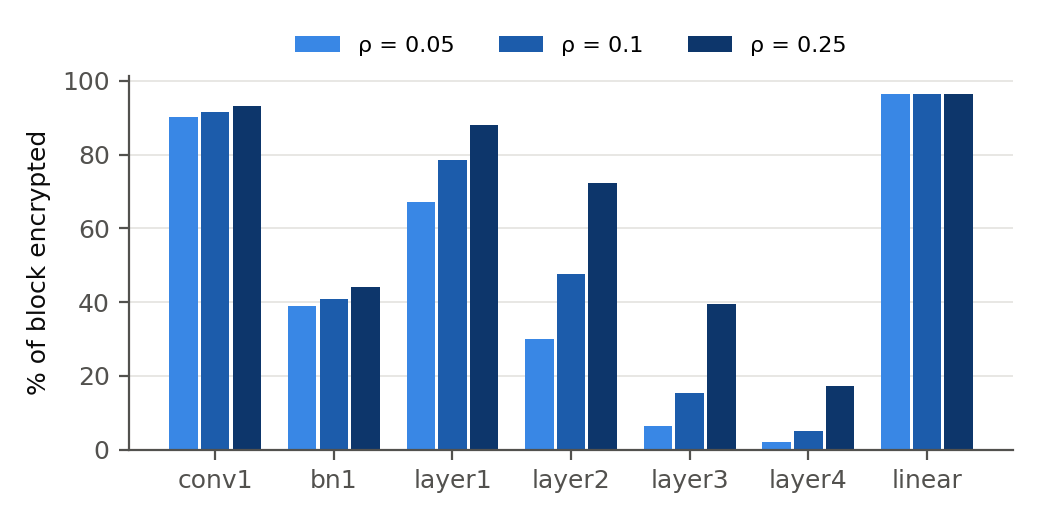}
  \caption{MaskCrypt mask density per ResNet-18 block.}
  \label{fig:density}
  \vspace{-0.2cm}
\end{figure}

Selective HE reduces this cost, but its per-weight masks do not align with model blocks. On ResNet-18, a 10\% MaskCrypt mask touches 54 of 122 tensors, including all large convolutions of \texttt{layer3} and \texttt{layer4}. Encrypting every touched tensor would thus cover 99.9\% of the model, although the mask selects as little as 0.8\% of some of these tensors. Mask density also varies widely across blocks (\cref{fig:density}), so a good plan should encrypt dense blocks whole and keep the per-weight mask in large sparse blocks.

\section{\sys Design}
\label{sec:method}

\subsection{System model and threat model}
\label{sec:threat}

\textbf{Parties.} $n$ clients hold private data and train the full model
locally. A \emph{coordinator} (the FL server's control plane) selects clients,
builds the per-round aggregation plan and dispatches functions; it never
handles encrypted data itself. \emph{Aggregator functions} run on a public
serverless platform and exchange data with clients through an object store.

\textbf{Keys.} Clients share one CKKS key pair, created by a key dealer (one
client or an out-of-band key-management flow). The cloud receives only the
\emph{public} context, which lets it add ciphertexts and multiply them by
plaintext scalars, but not decrypt. These operations need only the public
key; no relinearization or rotation keys are required. A shared key protects updates from the cloud but assumes honest
clients: a client that obtains another client's ciphertext could decrypt
it. Replacing it with a threshold or multi-key scheme is orthogonal to \sys.

\textbf{Adversary.} The cloud provider, the coordinator and the functions are
honest-but-curious: they follow the protocol but try to infer client data
from everything they observe, i.e., the plaintext parts of the updates, the
plan and the ciphertexts. Clients are honest and do not collude with the
cloud. Poisoning and malicious clients are out of scope. Like
MaskCrypt~\cite{hu2024maskcrypt}, we treat the positions that are encrypted as
public; their values are protected.

\subsection{Workflow of a round}
\label{sec:workflow}

\Cref{fig:framework} shows one round $t$. $\mathcal{C}_t$ is the set of
clients selected in round $t$, $n_i$ the number of local training examples
of client $i$, and $\alpha_i = n_i/\sum_{j\in\mathcal{C}_t} n_j$ its FedAvg
weight, i.e., its share of the selected clients' examples.
The model is a vector $w\in\mathbb{R}^N$ (the flattened state dictionary),
partitioned into contiguous \emph{blocks}
$\Blocks=\{b_1,\dots,b_K\}$ (by default, top-level modules).

\begin{enumerate}
  \item \textbf{Local training}. Each client $i$ trains from $w^{t}$ and obtains
        $w_i$ and the gradient $g_i$ of its local loss at $w_i$.
  \item \textbf{Selection}. Each client runs the
        pluggable selector and uploads the indices of its most sensitive
        weights.
  \item \textbf{Plan}. The coordinator merges the
        proposals into a mask $\Mask_t$, assigns each block a mode, cuts the
        blocks into shards and publishes the plan.
  \item \textbf{Selective encryption and upload}. For each shard, a client
        either encrypts its values with CKKS or serializes them in float32,
        and writes the object to storage.
  \item \textbf{Block-parallel aggregation}. One function per
        shard computes the weighted sum over clients. Encrypted shards go to
        HE aggregators, plaintext shards to plain aggregators, all in parallel.
  \item \textbf{Reconstruction}. Clients download the
        aggregated shards, decrypt the encrypted ones and scatter all values
        back into $w^{t+1}$.
\end{enumerate}

Steps 2--3 are repeated every $R$ rounds ($R{=}1$ by default); in between,
the previous plan is reused.

\subsection{Pluggable sensitivity selector}
\label{sec:sensitivity}

\sys does not define its own notion of sensitivity. Any selective-HE
selector that outputs a parameter-level mask can be plugged in; the rest of
the design (\cref{sec:plan,sec:shard,sec:agg}) only consumes the mask. We
use the gradient-guided selector of MaskCrypt~\cite{hu2024maskcrypt},
re-implemented from its reference code.
Let $\hat w_i$ be what an observer of the plaintext aggregates knows about
the model: the last global model, in which positions that were encrypted keep
their previous estimate (zero initially). Client $i$ scores every weight
\begin{equation}
  s_{i,j} = \big(\hat w_{i,j} - w_{i,j}\big)\, g_{i,j},
  \label{eq:score}
\end{equation}
where $w_{i,j}$ is client $i$'s locally trained value of weight $j$ and $g_{i,j}$ the local gradient at $w_{i,j}$. To first
order, $s_{i,j}$ is the decrease of client $i$'s local loss obtained by
moving weight $j$ from the observer's estimate to the client's value, so a
high score marks a weight whose exposure tells the observer much about the
client's training (e.g., $\hat w_{i,j}{=}0.2$, $w_{i,j}{=}0.05$,
$g_{i,j}{=}0.4$ give $s_{i,j}{=}0.06$). The client proposes the
indices of its top $k = \lfloor \rho N \rfloor$ scores, ordered by score:
$P_i = \mathrm{top}_k(s_i)$. The coordinator interleaves the proposals
round-robin ($P_{1,1}, P_{2,1}, \dots, P_{1,2}, \dots$), removes duplicates
and keeps the first $k$ indices. All clients must share one consensus mask
$\Mask_t$ so that encrypted values can be summed slot by slot; round-robin
gives each client the same number of turns, so every client contributes
at least its top $\approx k/|\mathcal{C}_t|$ indices, and indices that
several clients propose enter early. Lower-ranked indices of a client are
dropped, so a client with many unshared sensitive weights gets less
protection.

MaskCrypt spends alternate rounds on collecting proposals; \sys instead
proposes and uploads in the same round, as clients keep their trained weights
while the coordinator builds the plan. The implementation also includes
static (operator-chosen blocks), random and block-level selectors behind the
same interface; the evaluation uses MaskCrypt.

\subsection{Density-aware block plan}
\label{sec:plan}

\Cref{sec:motivation} showed that a parameter mask is dense in some blocks and
sparse in others. \sys therefore assigns each block a \emph{mode} from its
mask density $d_b = |\Mask_t \cap b|/|b|$ and a threshold $\delta$:
\begin{equation}
  \mathrm{mode}(b) =
  \begin{cases}
    \textsf{dense}  & d_b \ge \delta \ \text{or}\ b \in \mathcal{S}_{\mathrm{static}},\\
    \textsf{sparse} & 0 < d_b < \delta,\\
    \textsf{plain}  & d_b = 0.
  \end{cases}
  \label{eq:mode}
\end{equation}
A \textsf{dense} block is encrypted entirely; a \textsf{sparse} block
encrypts exactly $\Mask_t\cap b$ and sends the rest of the block in
plaintext; a \textsf{plain} block is not encrypted. The encrypted set is
\begin{equation}
  E_t = \bigcup_{\mathrm{mode}(b)=\textsf{dense}} b \;\cup\;
        \bigcup_{\mathrm{mode}(b)=\textsf{sparse}} (\Mask_t \cap b)
        \;\supseteq\; \Mask_t ,
\end{equation}
so \sys never protects less than the parameter-level mask. Promoting a
block to \textsf{dense} costs at most $(1-\delta)|b|$ extra encrypted values;
in exchange, the block is aggregated as one contiguous encrypted range,
needs no index metadata, and wastes no ciphertext slots on fragmentation.
Dense blocks are small in typical CNNs (the first convolution and the
classifier of ResNet-18 hold 0.06\% of its weights), so the overhead is small,
while the large sparse blocks keep their selectivity. $\delta{=}1$ recovers
parameter-level selection (except for static blocks), and
$\delta{\to}0$ encrypts every touched block.

\subsection{Memory-aware heterogeneous sharding}
\label{sec:shard}

Encrypted and plaintext values have very different footprints, so a uniform
shard size~\cite{barrak2026gradssharding} would either overflow HE functions
or waste plaintext ones. \sys sizes shards per \emph{kind}
$\kappa\in\{\mathsf{enc},\mathsf{plain}\}$ from the memory $M_\kappa$ of the
function type that aggregates them:
\begin{equation}
  |s|_{\max}^{\kappa} =
  \left\lfloor \frac{M_\kappa - m_0^{\kappa}}{c^{\kappa}\,\beta^{\kappa}} \right\rfloor ,
  \label{eq:shard}
\end{equation}
where $M_\kappa$ and $m_0^{\kappa}$ are in bytes, $\beta^{\kappa}$ is the
size of one model value (80.9\,B measured for CKKS, 4\,B for float32),
$c^{\kappa}$ the copies alive during streaming aggregation (accumulator,
current client, serialized input and output: $c^{\mathsf{enc}}=4$; the
plain function keeps float64 accumulators, which amounts to 24\,B per value,
$c^{\mathsf{plain}}=6$) and $m_0^{\kappa}$ the measured runtime baseline
(interpreter, libraries and, for HE, the public context: 450\,MB for HE and
200\,MB for plain functions). With $M_{\mathsf{enc}}=3{,}008$\,MB this gives
encrypted shards of up to 8.3M values, and with $M_{\mathsf{plain}}=1{,}024$\,MB
plaintext shards of up to 36M values. For every block, the coordinator splits the
list of encrypted indices into chunks of at most $|s|_{\max}^{\mathsf{enc}}$
and the plaintext indices into chunks of at most
$|s|_{\max}^{\mathsf{plain}}$. Each chunk is a shard and becomes one function
invocation. Shard identifiers and index lists are derived deterministically
from the plan, so clients, functions and reconstruction agree
without further coordination. Because memory per invocation depends only on
shard size, it is independent of the number of clients; more clients only
lengthen each function's streaming.

\subsection{Block-parallel serverless aggregation}
\label{sec:agg}

\begin{algorithm}[h!]
\caption{Aggregation function for shard $s$}
\label{alg:agg}
\small
\begin{algorithmic}[1]
\Require round $t$, shard $s$, kind $\kappa$, clients $\mathcal{C}_t$, weights $\alpha$
\State $acc \gets \bot$; load cached public context \Comment{no secret key}
\For{$i \in \mathcal{C}_t$} \Comment{stream one client at a time}
  \State $x \gets \textsc{Get}(t, i, s)$; \textbf{if} $\kappa=\mathsf{enc}$: deserialize
  \State $acc \gets acc + \alpha_i x$ \Comment{1 CKKS level}
\EndFor
\State $\textsc{Put}(t, \texttt{agg}, s, acc)$
\end{algorithmic}

\end{algorithm}
\vspace{-0.3cm}
Every shard is aggregated by one invocation of \cref{alg:agg}. The function
streams client objects from storage and keeps only the accumulator and the
current input. For encrypted shards, CKKS computes
$\Enc{\sum_i \alpha_i x_i}=\sum_i \alpha_i\Enc{x_i}$ with plaintext-scalar
multiplications and additions only, which consumes a single multiplicative
level; our CKKS parameters leave room for it, and the decrypted result
matches plaintext FedAvg up to CKKS noise. Invocations carry only the shard
identifier, the client list and the weights (a few hundred bytes), so the
6\,MB payload limit is never reached; the data moves through object storage.

The coordinator dispatches shards in one of two ways. \emph{Direct}
dispatch issues one synchronous invocation per shard from a thread pool and
reads billed duration and peak memory from the function log.
\emph{Workflow} dispatch starts one Step Functions execution whose Map state
iterates over the shards and routes each item, with a Choice state on its
kind, to the HE or plain aggregator, with retries on throttling. Both
use the same two function types, differing only in memory: HE aggregators
get enough memory for large encrypted shards, while plain aggregators stay
small and cheap.

\subsection{Reconstruction and the adversary's view}
\label{sec:recon}

After all functions return, clients fetch the aggregated shards, decrypt the
encrypted ones with the secret key and scatter every shard back to its
indices, which yields $w^{t+1}=\sum_i\alpha_i w_i$. The cloud learns the
plaintext aggregate on $[N]\setminus E_t$ and, as in MaskCrypt, the
positions $E_t$; it learns nothing about the values in $E_t$. Clients update
their estimate $\hat w$ of this view, which feeds the next sensitivity
scores (\cref{eq:score}): hidden weights keep a stale estimate and stay
attractive to protect.

\subsection{Cost model}
\label{sec:cost}

With per-GB-second price $p$, per-request price $q$, function memory
$M(s)$ (MB) and billed duration $T(s)$ of shard $s$, the cost and the latency
of aggregation in a round are
\begin{equation}
  C_t = \sum_{s\in\mathcal{S}_t} p\,\frac{M(s)}{1024}\,T(s) + q\,|\mathcal{S}_t| ,
  \qquad
  L_t \approx \max_{s\in\mathcal{S}_t} T(s) + L_{\mathrm{dispatch}} .
\end{equation}
$T(s)$ is dominated by reading $|\mathcal{C}_t|\,\beta^{\kappa}|s|$ bytes from
storage, so encrypting a value multiplies its cost by about 20: the encrypted
fraction $|E_t|/N$ is the main cost lever.

\subsection{Implementation and deployment}
\label{sec:impl}

A SAM template deploys an S3 bucket for shards, plans and the public
context, and two Lambda functions built from one container image: an
\emph{HE aggregator} (3,008\,MB) and a \emph{plain aggregator} (1,024\,MB),
both with a 900\,s timeout. The coordinator sizes shards from these memory
settings (\cref{eq:shard}) and dispatches them with parallel direct
invocations; a Step Functions state machine is an alternative dispatcher.
The secret key stays on clients, and warm containers cache the 1.9\,MB
public context. Tests check that encrypted aggregation matches FedAvg and
that the public context cannot decrypt.

\section{Experimental Methodology}
\label{sec:eval}

\textbf{Dataset and model.} CIFAR-10~\cite{krizhevsky2009cifar} contains
50,000 training and 10,000 test images across 10 classes. Following
MaskCrypt, we use 10,000 training images split IID across 10 clients, with
1,000 samples per client, and the full test set. The model is the CIFAR variant of
ResNet-18~\cite{he2016resnet} used by MaskCrypt: 11.18M values in 122 tensors,
grouped into 7 blocks (\texttt{conv1}, \texttt{bn1}, \texttt{layer1}--\texttt{4},
\texttt{linear}). To test a larger model, the feasibility and cost experiments also use ResNet-34
(21.3M values in 218 tensors, same 7 blocks), whose MaskCrypt mask comes from
three training rounds. \Cref{tab:config} summarizes the configuration.

\textbf{Compared configurations.} Plain-1 and Plain-B aggregate plaintext in
one function or in \sys's block shards (the latter corresponds to model
partitioning~\cite{barrak2026gradssharding}); FullHE-1 and FullHE-B encrypt
everything; MaskCrypt-1 encrypts the MaskCrypt mask and aggregates the whole
model in one function, which mirrors MaskCrypt's single-server
design~\cite{hu2024maskcrypt}; \sys uses the
block plan and shards. All share CKKS parameters and function code.

\textbf{Experiments.}
\emph{Feasibility:} FullHE-1 and MaskCrypt-1 in one 3,008\,MB function,
buffering all updates like a conventional server or streaming them, versus
\sys, with 10, 20 and 50 clients (synthetic updates with the real layouts
and round-3 masks); streamed MaskCrypt-1 is measured at 10 clients and its
time scaled linearly to 20 and 50; a configuration that runs out of memory is
infeasible.
\emph{Cost and latency:} all six configurations for both models, 10
clients, round-3 mask, three repetitions; single-function configurations
run on the 3,008\,MB HE function.
\emph{Training:} 50 rounds of Plain-B and \sys with aggregation on
Lambda.
\emph{Privacy:} Inverting Gradients~\cite{geiping2020inverting} (2,000 steps) on 8
images for no encryption, a random 10\% mask, MaskCrypt, \sys and full HE, with two attackers:
one that fills encrypted coordinates with its estimate, as in MaskCrypt, and
a mask-aware one that matches only the plaintext coordinates.

\textbf{Metrics.} Encrypted fraction $|E_t|/N$; upload per client; client
encryption time; aggregation latency (dispatch to last result); billed
duration and peak memory per invocation (Lambda logs); Lambda cost at list
price (S3 charges excluded); test accuracy; maximum absolute error against
plaintext FedAvg; and reconstruction PSNR.

\begin{table}[H]
  \centering
  \small
  \caption{Configuration.}
  \label{tab:config}
  \begin{tabular}{@{}lp{0.80\columnwidth}@{}}
    \toprule
    FL        & 10 clients, 5 per round, 50 rounds; 1 local epoch, batch 32, SGD (lr 0.01, momentum 0.9); FedAvg \\
    HE        & CKKS, $N{=}8192$, moduli $\{60,40,40,60\}$, scale $2^{40}$ \\
    Selection & MaskCrypt, $\rho{=}0.1$; $\delta{=}0.3$; plan every round \\
    Functions & HE 3,008\,MB (our account's Lambda limit), plain 1,024\,MB, 900\,s, x86\_64, us-east-1 \\
    Clients   & simulated on one EC2 instance, same region \\
    \bottomrule
  \end{tabular}
  \vspace{-0.3cm}
\end{table}
\section{Results}
\label{sec:results}

\begin{table}[!t]
  \centering
  \footnotesize
  \caption{Feasibility: peak memory (GB) / slowest invocation (s); inf.: out
  of memory. ``-1'': whole model in one 3,008\,MB function.
  $^\dagger$Estimated from the 10-client measurement.}
  \label{tab:e1}
  \setlength{\tabcolsep}{2.2pt}
  \begin{tabular}{@{}lcccccc@{}}
    \toprule
    & \multicolumn{3}{c}{ResNet-18 (clients)} & \multicolumn{3}{c}{ResNet-34 (clients)} \\
    \cmidrule(lr){2-4}\cmidrule(l){5-7}
    Configuration & 10 & 20 & 50 & 10 & 20 & 50 \\
    \midrule
    FullHE-1, buffered    & inf. & inf. & inf. & inf. & inf. & inf. \\
    FullHE-1, streamed    & inf. & inf. & inf. & inf. & inf. & inf. \\
    MaskCrypt-1, buffered & 1.8/21 & 2.3/34 & inf. & 2.0/34 & inf. & inf. \\
    MaskCrypt-1, streamed & 1.2/18 & 1.2/37$^\dagger$ & 1.2/91$^\dagger$ & 1.5/31 & 1.5/63$^\dagger$ & 1.5/157$^\dagger$ \\
    \sys (per shard)      & 1.0/8 & 1.0/17 & 0.8/41 & 1.0/16 & 0.8/35 & 1.4/82 \\
    \bottomrule
  \end{tabular}
  \vspace{-0.3cm}
\end{table}

\textbf{Feasibility.} A single function hits a memory ceiling that grows
with client count and model size; our account's 3,008\,MB cap reaches this
ceiling early, while Lambda's 10,240\,MB maximum merely shifts the point at
which it is reached (\cref{tab:single}). Within
our limit, full HE does not fit
one function for either model, even with ten clients and even when updates
are streamed (\cref{tab:e1}). Buffered, MaskCrypt-1 runs out of
memory at 50 clients for ResNet-18 and at 20 for ResNet-34. Streamed, it fits (we measured
1.2--1.5\,GB at 10 clients in the cost experiment), but one function processes every client
serially, so its time grows linearly: it is estimated to reach 91 and
157\,s at 50 clients, about twice \sys's measured 41 and 82\,s, at similar
Lambda cost. Its memory also grows with the model: at the measured 55--75\,B per
weight, one streaming function holds roughly 35--50M weights at 3,008\,MB and
140--190M at Lambda's 10,240\,MB maximum (estimated). \sys's shards stay
below 1.4\,GB for both models and all client counts we tested. \sys removes
the single-function memory bottleneck by adding shards as model size grows,
and more clients only lengthen each shard's time (8 to 41\,s and 16 to
82\,s), far below the 900\,s limit.

\begin{table}[!htb]
  \centering
  \footnotesize
\caption{Cost (10 clients, 3-run mean; ResNet-18/34) and privacy (PSNR, ResNet-18; fill/mask-aware attacker; lower is better). m\$: Lambda cost/round, excluding S3; inf.: OOM.}
  \label{tab:e2}
  \setlength{\tabcolsep}{2.6pt}
  \begin{tabular}{@{}lccccc@{}}
    \toprule
    Config. & Enc.\,\% & Up (MB) & Agg.\,(s) & m\$ & PSNR \\
    \midrule
    Plain-1     & 0 / 0     & 43 / 81     & 8.5 / 14.0   & 0.41 / 0.69  & \multirow{2}{*}{34.4} \\
    Plain-B     & 0 / 0     & 43 / 81     & 7.0 / 11.3   & 0.21 / 0.37  & \\
    FullHE-1    & 100 / 100 & 865 / 1645  & inf. / inf.  & inf. / inf.  & \multirow{2}{*}{9.2} \\
    FullHE-B    & 100 / 100 & 865 / 1645  & 112.4 / 109.8 & 8.93 / 16.26 & \\
    MaskCrypt-1 & 10 / 10   & 125 / 237   & 18.6 / 31.7  & 1.25 / 2.22  & 11.1 / 38.2 \\
    \sys        & 11 / 11   & 134 / 254   & 8.8 / 16.7   & 1.24 / 2.20  & 10.2 / 40.3 \\
    \bottomrule
  \end{tabular}
  \vspace{-0.6cm}
\end{table}

\begin{figure}[H]
  \centering
  \includegraphics[width=\columnwidth]{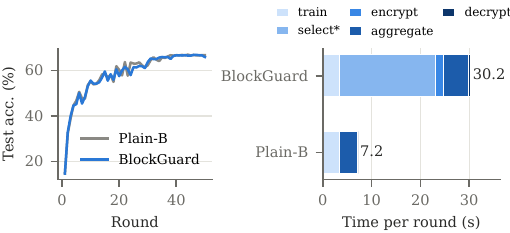}
\caption{Training (ResNet-18, 50 rounds): test accuracy and mean round time. *Client scoring is sequential in simulation.}
  \label{fig:e3}
\end{figure}

\textbf{Cost and latency.} \sys encrypts 11\% of each model, uploads
$6.5\times$ less than full HE and encrypts on the client $8.5\times$ faster
(2.0 vs.\ 17.3\,s for ResNet-18). It aggregates $1.9$--$2.1\times$ faster than
MaskCrypt-1 at similar Lambda cost. It is $6.6$--$12.8\times$ faster than
full HE split into blocks (FullHE-B) and incurs $7.2$--$7.4\times$ lower Lambda
aggregation cost (\cref{tab:e2}). The gain over MaskCrypt-1 combines
block-parallel execution and density-aware planning.
Compared with plaintext block aggregation, it adds 1.8 and 5.4\,s
(ResNet-18/34).

\textbf{Training.} Test accuracy is comparable and the curves overlap
(\cref{fig:e3}): after 50 rounds, \sys reaches 65.9\% and Plain-B 66.7\% (best 66.9\% vs.\ 67.0\%). The
decrypted model stays within $2.1\times10^{-4}$ of plaintext FedAvg, the same
order as float32 rounding on the plaintext path ($1.2\times10^{-4}$), while
10.3--13.8\% of the model is encrypted per round:
\texttt{conv1}, \texttt{bn1}, \texttt{layer1}, \texttt{layer2} and
\texttt{linear} are dense and encrypted whole, while \texttt{layer3} and
\texttt{layer4}, which hold 94\% of the weights, keep a sparse mask (18\% and
2\% encrypted on average). The plan is the same from round 2 on. Most extra time per
round is the clients' MaskCrypt scoring, which runs in parallel on real
devices; encryption and aggregation add 3\,s.

\begin{figure}[t]
  \centering
  \includegraphics[width=\columnwidth]{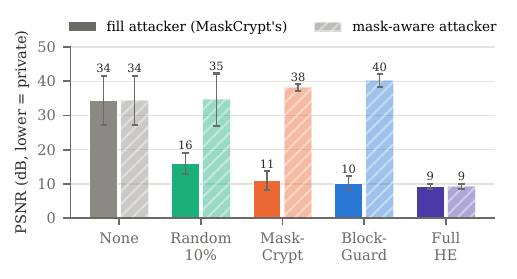}
  \caption{Privacy: PSNR over 8 images (lower is better)}  \label{fig:e4}
  \vspace{-0.5cm}
\end{figure}

\textbf{Privacy.} Against MaskCrypt's attacker, which fills encrypted
coordinates with its estimate, MaskCrypt (11.1\,dB) and \sys (10.2\,dB) come
close to full HE (9.2\,dB), against 34.4\,dB without encryption and 15.9\,dB
for a random 10\% mask (\cref{fig:e4}); \sys's superset mask helps slightly. A mask-aware
attacker that uses only the unencrypted coordinates, however, reconstructs
images as well as without encryption (38.2\,dB for MaskCrypt and 40.3\,dB for \sys, vs.\ 34.4\,dB without encryption). Protection
therefore depends on how the attacker treats the encrypted coordinates.
This limit applies to selective HE in general, not only to \sys: encrypting
about 10\% of the weights does not by itself stop gradient leakage.

\textbf{Limitations.} Our evaluation uses CIFAR-10, ResNet-18/34, IID
clients, one CKKS configuration, and AWS Lambda. High-client-count MaskCrypt
results are projected from 10-client measurements, and our comparison does
not isolate block parallelism from density-aware planning, break down a
function's time into storage, deserialization and HE arithmetic, or compare
the end-to-end cost of a training run with an always-on EC2 aggregator.
Selective HE also leaves each client's plaintext coordinates visible to
mask-aware or stronger attackers; masking the plaintext shards would hide
them. Larger functions would let more baselines fit.

\section{Conclusion}
\label{sec:conclusion}

\sys makes selective-HE aggregation fit serverless functions. It encrypts
dense sensitive blocks whole, keeps the per-weight mask in sparse blocks,
and cuts every block into shards that functions aggregate in parallel. On
AWS Lambda with ResNet-18 and ResNet-34, \sys works where one function runs
out of memory, aggregates $1.9$--$2.1\times$ faster than MaskCrypt in one
function, costs $7\times$ less than full HE, and matches plaintext accuracy.
Our results also show a limit of selective HE: an attacker who uses only the
unencrypted weights still reconstructs images. Future work will mask the
plaintext shards, add a threshold key, and auto-tune $\delta$ and function
sizes.

\bibliographystyle{ACM-Reference-Format}
\bibliography{references}

\end{document}